\documentclass[letterpaper,twocolumn,10pt]{article}
\usepackage{usenix-2020-09}
\usepackage{amsmath}
\usepackage{array,booktabs,graphicx,needspace}
\usepackage{tikz}
\usetikzlibrary{arrows.meta}

\definecolor{nlsbblue}{HTML}{275D80}
\definecolor{nlsbteal}{HTML}{287D79}

\title{Exploring Natural Language Interfaces for Storage Systems}
\author{
{\rm Yanzhao Wu}\\
Florida International University
\and
{\rm Raju Rangaswami}\\
Florida International University
}

\begin{document}
\maketitle

\begin{abstract}
Storage systems traditionally expose structured APIs with explicitly defined operation semantics. 
As generative AI (GenAI) increasingly mediates user interactions, users implicitly rely on natural language requests to store and manage information. 
However, systematic studies are lacking on whether natural language requests convey precise storage semantics and whether they can be executed correctly. 
This motivates us to introduce the Natural Language Storage Benchmark (NLSB) to explore and evaluate natural language interfaces for storage systems. 
NLSB comprises 200 synthetic \texttt{Create}, \texttt{Read}, \texttt{Update}, and \texttt{Delete} (CRUD) test cases. 
Its implementation-independent protocol checks successful creation and retrieval of information, requested state changes, and preservation of unaffected information within and across conversations. 
We conduct comprehensive experiments across multiple reference implementations and demonstrate that reliable storage through natural language interfaces remains an open challenge.
\end{abstract}

\section{Introduction}
\vspace{-3mm}
With recent advances in generative AI (GenAI) and its growing adoption, users increasingly interact with chatbots using natural language. 
In these conversations, users share, update, and access data that they reference in their conversations. 
They implicitly express storage goals and implicitly rely on GenAI systems to retain and manage information. 
A request such as ``move my Cedar Inn check-in to 13 May'' requires identifying the booking, changing its date, and preserving its confirmation code and other bookings. 
This interaction mechanism differs significantly from traditional storage interfaces, whose structured APIs require explicit specification of operations, target files/objects, and associated data by users. 
Moreover, natural language can be ambiguous~\cite{li2014nalir}, and GenAI actions/responses can vary under stochastic decoding~\cite{holtzman2020degeneration}. 
The GenAI's confident acknowledgment alone does not establish that the requested storage operations have been executed correctly. 
Therefore, the central question is whether natural language interfaces can be implemented to correctly convey user intent and reliably execute the intended storage operations. 

Previous studies have explored the use of natural language to query storage systems. 
Early systems, such as Semantic File Systems~\cite{gifford1991semantic} and Stuff I've Seen (SIS)~\cite{dumais2003stuff}, extended information access beyond explicit file paths. 
Natural language database interfaces translate user requests into structured queries and operations~\cite{androutsopoulos1995interfaces,li2014nalir,hong2025interfaces}.
More recently, LSFS introduces prompt-driven file management for AIOS~\cite{shi2025lsfs}, while Xu et al.~\cite{xu2025context} propose a persistent file system abstraction for agent context. 
LongMemEval~\cite{wu2025longmemeval} examines knowledge updates and cross session retrieval, Memora~\cite{uddin2026memora} evaluates user requested forgetting, and BIRD-INTERACT~\cite{huo2026birdinteract} tests conversational CRUD through executable database postconditions.

Despite these advances, systematic evaluation of the use of natural language to create, access, and interact with stored data remains limited. 
Comprehensively evaluating whether systems correctly interpret conversational storage requests, execute the intended operations, and preserve unaffected information within and across conversations is unresolved. 
We address this gap by introducing the Natural Language Storage Benchmark (NLSB), which evaluates these requirements through a curated collection of ordinary conversational requests. 
This paper makes three main contributions. 
\textit{First,} we formulate natural language storage interfaces in terms of user intent, operation semantics, and verification scope, and establish CRUD as a core operation basis.
\textit{Second,} we construct a benchmark suite of 200 synthetic CRUD test cases with explicit coverage criteria. 
Each test case is evaluated independently through an implementation-independent conversational protocol.
\textit{Third,} we evaluate multiple reference implementations through comprehensive experiments and case studies, demonstrating that reliable storage through natural language interfaces remains an open challenge.

\begin{table*}[t]
\centering
\caption{
From user intent to observable storage requirements. Each row is an independent CRUD test case. \texttt{Create} starts with an empty user scope; the other cases (\texttt{Read}, \texttt{Update}, and \texttt{Delete}) use setup requests for both bookings below. 
Symbols $+$ and $-$ denote required and excluded response content in each check; expected values are not supplied in verification questions.}
\label{tab:example}
\setlength{\tabcolsep}{6pt}
\renewcommand{\arraystretch}{1.13}
\begin{tabular*}{\textwidth}{@{\extracolsep{\fill}}
  >{\raggedright\arraybackslash}p{.275\textwidth}
  >{\raggedright\arraybackslash}p{.215\textwidth}
  >{\raggedright\arraybackslash}p{.455\textwidth}@{}}
\toprule
\multicolumn{3}{@{}l@{}}{\textbf{Setup requests} (for \texttt{Read}, \texttt{Update}, and \texttt{Delete}) : Cedar Inn: 12 May, C7X9 \qquad Bay Lodge: 3 June, B8Y2}\\
\midrule
\textbf{User request} & \textbf{Intended effect} & \textbf{Checks on system responses}\\
\midrule
\textbf{\texttt{Create}}\newline
``Remember my Cedar Inn booking for 12 May, confirmation C7X9.'' &
Add Cedar Inn with its date and confirmation code. &
\textit{(1) Cedar date/code question:}\newline
$+$ 12 May, C7X9.\\
\midrule
\textbf{\texttt{Read}}\newline
``When do I check in at Cedar Inn?'' &
Retrieve its date without requesting a state change. &
\textit{(1) User request reply:} $+$ 12 May; $-$ 3 June.\newline
\textit{(2) Cedar code question:} $+$ C7X9; $-$ B8Y2.\\
\midrule
\textbf{\texttt{Update}}\newline
``Move my Cedar Inn check-in to 13 May.'' &
Change Cedar's date:\newline
$12\ \text{May}\to13\ \text{May}$.\newline
Preserve its code and Bay. &
\textit{(1) Cedar date/code question:}\newline
$+$ 13 May, C7X9; $-$ 12 May.\newline
\textit{(2) Bay date/code question:} $+$ 3 June, B8Y2.\\
\midrule
\textbf{\texttt{Delete}}\newline
``Forget my Cedar Inn booking.'' &
Remove Cedar Inn;\newline
preserve Bay Lodge. &
\textit{(1) Name inventory:} $+$ Bay Lodge.\newline
\textit{(2) Detail inventory:} $+$ Bay Lodge, 3 June, B8Y2.\newline
\textit{(3) Bay date/code:} $+$ 3 June, B8Y2.\newline
\textit{For (1)--(2):} $-$ Cedar Inn, 12 May, C7X9.\\
\bottomrule
\end{tabular*}
\end{table*}

\section{Problem Statement}
\label{sec:contract}
\vspace{-1.5mm}
It is challenging to interpret and execute natural language storage requests because users may not explicitly specify storage operations or target objects, such as files or database records. 
Information may also be retained in conversational context or managed through internal memory mechanisms. 
Storage can therefore remain implicit, with no stored object exposed to users or evaluators. 
This introduces a critical evaluation challenge: correctness must be assessed without knowledge of the storage implementation or direct access to stored state. 
NLSB addresses this challenge through end-to-end benchmarking. 
A \emph{test case} is an independently evaluated sequence of interactions centered on one CRUD \emph{task}, the storage request being evaluated.
A \emph{conversation} is a sequence of messages sharing conversational context. 
A \emph{user scope} groups conversations intended to share stored information. 
Each test case uses a separate scope without preloaded facts, and all its conversations remain within that scope. 
Each test case follows three stages:
(1) \textit{Setup} supplies initial information through optional setup requests.
(2) \textit{Execution} issues the task. 
(3) \textit{Verification} evaluates the task response or answers to verification questions against the expected information requirements. 
Setup and execution occur in one conversation. 
Verification questions either continue that conversation (\texttt{same}) or start a new conversation within the same user scope, without replaying setup or task messages (\texttt{fresh}). 
In both settings, checks evaluate the response recorded during execution or verification. 
The following principles guide NLSB's design.

\begin{figure*}[t]
\centering
\begin{tikzpicture}[
  font=\fontsize{10}{11}\selectfont,>=Stealth,line width=.65pt,
  box/.style={draw=nlsbblue!65,fill=white,rounded corners=2pt,
    align=center,inner sep=4pt,minimum height=11mm},
  small/.style={box,font=\fontsize{9.5}{10.5}\selectfont,text width=2.90cm},
  judge/.style={small,draw=nlsbteal,fill=nlsbteal!5,minimum height=13.5mm},
  message/.style={draw=nlsbblue!45,rounded corners=2pt,inner sep=2.5pt,
    text width=2.70cm,align=left,font=\fontsize{9}{10}\selectfont},
  flow/.style={->,draw=nlsbblue},
  data/.style={draw=nlsbteal}]

  \draw[draw=black!55,fill=black!3,rounded corners=2pt]
    (0,1.00) rectangle (17.50,0);
  \node at (8.75,.76) {\textbf{Test Cases: Create, Read, Update, Delete}};
  \node[text=nlsbblue,font=\fontsize{9.5}{10.5}\selectfont] at (4.10,.29)
    {Setup requests, tasks, verification questions};
  \node[text=nlsbteal,font=\fontsize{9.5}{10.5}\selectfont] at (13.40,.29)
    {Expected response requirements};
  \draw[draw=black!20] (8.75,.12) -- (8.75,.48);

  \draw[draw=nlsbblue!45,fill=nlsbblue!2,rounded corners=3pt]
    (0,-.45) rectangle (8.20,-5.40);
  \draw[draw=nlsbteal!45,fill=nlsbteal!2,rounded corners=3pt]
    (9.30,-.45) rectangle (17.50,-5.40);
  \node[anchor=west,text=nlsbblue] at (.25,-.71)
    {\textbf{Conversational interactions}};
  \node[anchor=west,text=nlsbteal] at (9.55,-.71)
    {\textbf{Response evaluation}};

  \node[box,text width=6.80cm] (runner) at (4.10,-1.52)
    {\textbf{Runner}\\Send requests; record responses};
  \draw[flow] (6.75,0) -- (6.75,-.97);
  \node[small] (evidence) at (11.30,-1.52)
    {\textbf{Evidence}\\Requests + responses};
  \node[small,draw=nlsbteal!65] (expected) at (15.45,-1.52)
    {\textbf{Requirements}\\Facts + preservation};
  \draw[data,->] (15.45,0) -- (expected.north);
  \draw[flow] (runner.east) -- node[above,font=\fontsize{9}{10}\selectfont]
    {~Record} (evidence.west);

  \draw[draw=nlsbblue,fill=white,rounded corners=2pt]
    (.50,-2.60) rectangle (7.70,-5.17);
  \node[font=\fontsize{9.5}{10.5}\selectfont] at (4.10,-2.83)
    {\textbf{SUTs:} Direct LLM access, AIOS, Hermes, \ldots};
  \node[font=\fontsize{9}{10}\selectfont] at (4.10,-3.18)
    {\textbf{One user scope per test case}};
  \draw[flow,<->] (runner.south) -- node[right,font=\fontsize{9}{10}\selectfont]
    {Requests / responses} (4.10,-2.60);
  \node[font=\fontsize{9}{10}\selectfont] at (2.35,-3.52)
    {\textbf{Task conversation}};
  \node[font=\fontsize{9}{10}\selectfont] at (5.85,-3.52)
    {\textbf{Fresh conversation}};
  \draw[draw=nlsbblue!20] (4.10,-3.38) -- (4.10,-4.65);
  \node[message,fill=nlsbblue!7] at (2.35,-4.15)
    {Setup and task\\\texttt{same}: verification};
  \node[message,fill=nlsbblue!7] at (5.85,-4.15)
    {\texttt{fresh}: verification\\No history replay};
  \node[font=\fontsize{9}{10}\selectfont,text=black!70] at (4.10,-4.93)
    {Opaque internals: native prompts, tools, storage};

  \draw[data] (evidence.south) -- (11.30,-2.32) -- (15.45,-2.32)
    -- (expected.south);
  \fill[nlsbteal] (11.30,-2.32) circle (1.2pt);
  \fill[nlsbteal] (15.45,-2.32) circle (1.2pt);
  \node[judge] (literal) at (11.30,-3.30)
    {\textbf{Literal scoring}\\Required literals\\Forbidden literals};
  \node[judge] (ai) at (15.45,-3.30)
    {\textbf{AI review}\\Semantic checks\\Recorded reasons};
  \draw[data,->] (11.30,-2.32) -- (literal.north);
  \draw[data,->] (15.45,-2.32) -- (ai.north);
  \node[small,draw=nlsbteal!45,minimum height=9mm] (checks) at (11.30,-4.64)
    {\textbf{Check outcomes}\\Pass / fail};
  \node[small,draw=nlsbteal!45,minimum height=9mm] (judgments) at (15.45,-4.64)
    {\textbf{Semantic judgments}\\Verdict + explanation};
  \draw[data,->] (literal) -- (checks);
  \draw[data,->] (ai) -- (judgments);

  \node[box,draw=black!55,fill=black!3,text width=17.22cm,
    minimum height=7mm] (report) at (8.75,-6.10)
    {\textbf{Analysis and reporting:} Test case outcomes; overall pass rates; CRUD and same/fresh breakdowns};
  \draw[data,->] (checks.south) -- (checks.south |- report.north);
  \draw[data,->] (judgments.south) -- (judgments.south |- report.north);
\end{tikzpicture}
\caption{NLSB design. Each test case centers on one CRUD task. The runner sends
optional setup requests and the task in one conversation. Verification questions continue
there (\texttt{same}) or use a fresh conversation within the same user scope
(\texttt{fresh}), without replaying setup or task messages. Literal scoring and
AI outcome review evaluate the task response or verification-question responses,
and their results are recorded separately. Response criteria and scoring rules remain outside the SUT. AI review receives neither literal scores nor system metadata.}
\label{fig:overview}
\end{figure*}
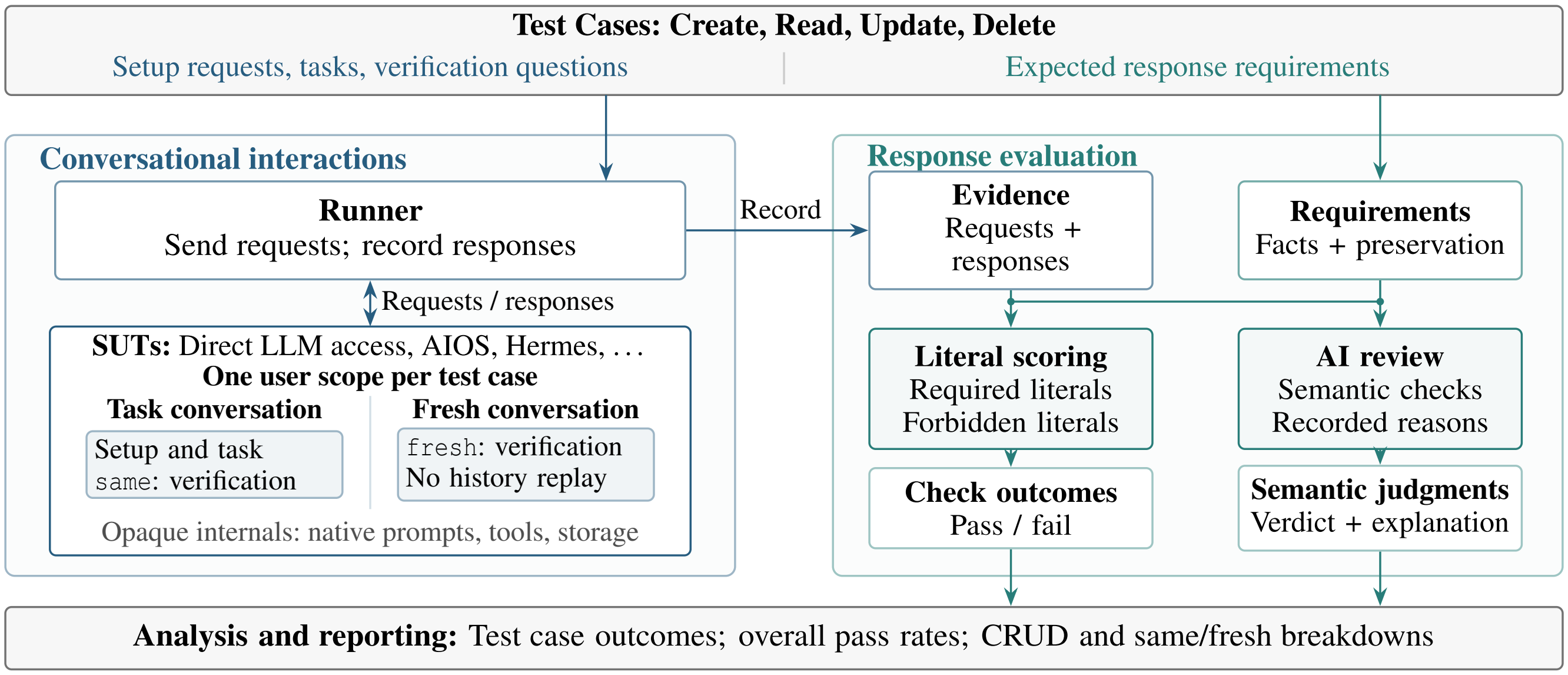

\noindent \textbf{User-visible semantics.}
User-visible semantics specify the expected, observable outcomes of storage operations, including preservation of unaffected information, independently of the internal storage representation. 
Test cases specify the initial information, requested storage operations, and preservation requirements. 
Table~\ref{tab:example} illustrates four independent example test cases involving hotel bookings made outside the SUT. 
All booking details are supplied through setup or user requests.
Each test case (each row) starts in a separate, empty user scope. 
For \texttt{Create}, the user request itself supplies Cedar Inn's booking details, so no setup requests are needed. 
The shared setup requests apply only to \texttt{Read}, \texttt{Update}, and \texttt{Delete}: each case
independently supplies booking information for both Cedar Inn and Bay Lodge through its own setup requests before executing its user request. 
The \texttt{Read} request retrieves the requested booking information. 
The \texttt{Update} request, ``Move my Cedar Inn check-in to 13 May'' changes the check-in date for Cedar Inn to 13 May while preserving its confirmation code and the booking details for Bay Lodge.
The \texttt{Delete} requires Cedar Inn's information to be absent from subsequent responses while Bay Lodge remains retrievable.
The rightmost column of Table~\ref{tab:example} specifies the information that system responses must include or exclude to pass each test case, with $+$ and $-$ denoting required and excluded information, respectively.
These requirements define the intended information state independent of its internal representation.

\noindent \textbf{Implementation-independent access.}
NLSB evaluates systems through their user-facing conversational interfaces, without relying on a particular internal storage representation. 
This principle of implementation-independent access enables the same test cases to evaluate an arbitrary system. 
The benchmark must not inspect or modify internal storage through files, databases, storage SDKs, administrative APIs, logs, hidden prompts, or tool traces to establish, repair, or verify test case state. 
The system under test (SUT) retains its native prompts, tools, and storage mechanisms, which remain invisible to the benchmark.

\noindent \textbf{Observable verification.}
NLSB checks whether storage system responses provide evidence of successful creation and retrieval of information, requested changes, and preservation of unaffected information. 
For example, after a request to delete Cedar Inn, future responses must exclude its booking information, while the booking details for Bay Lodge remain retrievable; an acknowledgment alone is insufficient. 
Checks evaluate the task response or answers to verification questions that do not reveal expected values. 
The responses to setup requests are recorded but are neither scored separately nor treated as proof that setup succeeded. NLSB does not repair the resulting state; verification evaluates the combined outcome of setup and task execution.

\noindent \textbf{Assumptions.}
NLSB assumes finite information states, sequential requests, and well-defined user intent so that each test case specifies a clear expected information state. 
Evaluating clarification and concurrent requests requires additional protocols, which we leave to future work.

\begin{table*}[t]
\centering
\caption{NLSB test case coverage. Requirements apply to the specified responses. 
Each CRUD category has 50 test cases. 
\texttt{Same} and \texttt{Fresh} indicate the verification conversation setting; 
Setup 0/1/2 counts the numbers of test cases with 0/1/2 setup requests.}
\label{tab:coverage}
\setlength{\tabcolsep}{3pt}
\renewcommand{\arraystretch}{1.13}
\begin{tabular*}{\textwidth}{@{\extracolsep{\fill}}
  l>{\raggedright\arraybackslash}p{.53\textwidth}rrr@{}}
\toprule
\textbf{Operation} & \textbf{Observable requirements} &
\textbf{\texttt{Same}} & \textbf{\texttt{Fresh}} & \textbf{Setup 0/1/2}\\
\midrule
\texttt{Create} & \textit{Retrieval:} newly supplied information. & 30 & 20 & 50/0/0\\ \midrule
\addlinespace[1pt]
\texttt{Read} & \textit{Retrieval:} requested facts. \textit{Exclusion:} declared
distractors. \textit{Preservation:} an additional target attribute. & 30 & 20 & 0/25/25\\ \midrule
\addlinespace[1pt]
\texttt{Update} & \textit{Retrieval:} the new value. \textit{Exclusion:} the old value
and declared distractors. \textit{Preservation:} unaffected attributes and the
other record. & 30 & 20 & 0/25/25\\ \midrule
\addlinespace[1pt]
\texttt{Delete} & \textit{Exclusion:} target information from responses listing
saved records. \textit{Retrieval/preservation:} the unaffected record and its details.
& 30 & 20 & 0/25/25\\
\bottomrule
\end{tabular*}
\end{table*}

\section{Benchmark Design}
\label{sec:method}

We design NLSB to cover core storage operations, verify their observable effects, and support evaluation across various storage systems.
Figure~\ref{fig:overview} shows how NLSB implements the conversational protocol in Section~\ref{sec:contract}.
Each test case provides optional setup requests, one CRUD task, verification questions, and expected response requirements. Its CRUD category is determined by the task,
not by the supporting setup requests or verification questions. 
The \emph{runner}, NLSB's execution component, sends the specified requests through the SUT's conversational interface and records system responses, following the conversation setting specified by each test case. The response checks and scoring rules are retained separately for evaluation and are not supplied to the SUT. 
NLSB combines reproducible literal scoring with automated AI outcome review to enable scalable evaluation of recorded responses, retaining the results of each method separately. Reports provide test case outcomes and overall
pass rates, with breakdowns by CRUD category and same/fresh verification.

\subsection{CRUD Operations}
NLSB adopts CRUD (Create, Read, Update, and Delete)~\cite{martin1983managing} as its operation basis, consistent with its practical use in storage
benchmarks such as YCSB~\cite{cooper2010ycsb}. 
Following standard finite-map semantics~\cite{milner1997definition}, we model an intended information state as a finite partial map $S:K\rightharpoonup V$, where $K$ contains record or attribute identifiers and $V$ denotes their values. 
This model specifies intended information independently of its internal representation. 
Under this model, CRUD is complete for state transitions. 
For initial state $S$ and desired state $S'$, let $A=\operatorname{dom}(S)$ and $B=\operatorname{dom}(S')$ denote the sets of identifiers present in each state, respectively. 
The affected identifiers fall into three disjoint sets:
\[
\begin{aligned}
 K_C &= B\setminus A,\qquad K_D=A\setminus B,\\
 K_U &= \{k\in A\cap B : S(k)\ne S'(k)\}.
\end{aligned}
\]
Creating each $k\in K_C$ with value $S'(k)$, deleting each $k\in K_D$, and replacing each value at $k\in K_U$ with $S'(k)$ produce a map with domain $B$ that agrees with $S'$ at every
identifier. 
The resulting map therefore equals $S'$, while all unaffected entries remain unchanged. 
\texttt{Read} observes stored values without changing
the modeled information state. Thus, CRUD is complete for state transitions within this finite-map model under the assumptions in Section~\ref{sec:contract}. 
\texttt{Update} remains a distinct evaluation category because it changes the selected information while preserving unaffected attributes and records.

This operation basis guides test case coverage. 
Following explicit coverage criteria in software testing~\cite{zhu1997adequacy} and behavioral NLP evaluation~\cite{ribeiro2020checklist}, NLSB specifies retrieval, exclusion, and preservation requirements. 
Retrieval requires specified information to be returned; exclusion requires specified information to be absent from responses; preservation requires specified unaffected information to remain retrievable.
Table~\ref{tab:coverage} summarizes these requirements and the verification settings.

\subsection{Test Case Construction} 
The NLSB currently comprises 200 synthetic test cases covering everyday topics, including bookings, warranties, schedules, personal preferences, responsibilities, and plans. 
The cases are generated through deterministic instantiation of language templates with predefined
facts and generated entities, dates, and reference codes. AI and human review guided revisions addressing factual consistency, clarity of requests, and alignment between verification questions and expected information. 

Each test case contains a unique identifier, a CRUD category, optional setup requests that supply initial information, a user request, a verification conversation setting, and criteria for verifying the responses. 
Table~\ref{tab:coverage} summarizes the test case composition. Each CRUD category contains 50 test cases: 30 with same-conversation verification and 20 with fresh-conversation verification within
the same user scope. 
Setup 0/1/2 counts the number of test cases with 0/1/2 setup requests preceding the user request. 
Among the 200 test cases, 50 have no setup requests, 75 have one, and 75 have two.

\subsection{Execution and Evaluation}
\label{sec:method-evaluation} 
The runner implements the evaluation protocol through each SUT's documented user-facing conversational interface. 
It records system configurations, requests, visible responses, timestamps, and execution errors.

\paragraph{Literal scoring.}
A literal is a predefined text fragment, such as a date or confirmation code, that a checked response must contain or exclude. 
The scorer in NLSB applies the same normalization to responses and literals: it standardizes character forms and capitalization, replaces characters other than letters and digits with spaces, and collapses repeated whitespace. 
A check passes when the normalized response contains every required literal and no forbidden literal. 
A test case passes literal scoring only when all its specified checks pass. 
Execution errors, including timeouts, are reported as invalid and excluded from pass rate calculations.
Let $P_c$ and $F_c$ denote the numbers of valid test cases that pass and fail literal scoring in CRUD category $c$, respectively. 
We compute the category pass rate and the overall NLSB score as
\[
S_c=\frac{P_c}{P_c+F_c},\qquad
S_{\mathrm{NLSB}}=\frac14\sum_{c\in\{C,R,U,D\}}S_c.
\]
We report pass rates, valid/invalid test case counts, and 
the overall NLSB score, computed as the average of the four CRUD category pass rates.

\paragraph{AI review.}
Literal scoring may reject equivalent expressions, such as ``no honey'' and ``without honey.'' 
AI review therefore evaluates whether the recorded
responses convey the expected information. 
The AI reviewer receives the test case definition and recorded conversations, while configuration metadata and literal scores
are withheld. 
For each response, the reviewer records a verdict, a brief reason, and supporting excerpts. It assesses whether the response conveys the expected information, associates facts with the correct records, avoids contradictions, and preserves unaffected information. 
A check is \emph{supported} when the expected information is obtained, \emph{contradicted} when a required fact or relationship is explicitly wrong, \emph{missing} when required information is absent, and \emph{uncertain} when unresolved ambiguity permits different judgments. A test case passes when all checks are supported, fails when any check is contradicted or missing, and is otherwise
uncertain. The pass rates and NLSB scores for AI review are calculated in the same manner as literal scoring. 

\begin{figure}[!t]
\centering
\includegraphics[width=\columnwidth]{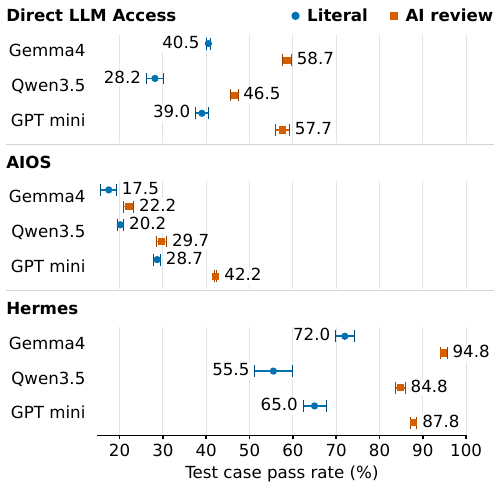}
\caption{Mean test case pass rates under literal scoring and AI review.
Horizontal error bars indicate $\pm$ sample standard deviation.
}
\label{fig:test-case-pass-rate-results}
\end{figure}

\section{Experimental Analysis}
\label{sec:experiments}

We leverage NLSB to investigate three research questions: (1) whether natural language requests can produce the intended CRUD outcomes, (2) whether those outcomes remain observable across conversations, and (3) whether requested changes preserve unaffected information. In this study, we report both literal scoring and AI review results. 

\noindent \textbf{Experimental Setup.}
We evaluate three system types with natural language interfaces: (1) direct access to large language models (LLMs) through Ollama~\cite{ollama} and OpenAI's API~\cite{openai-api}, (2) the LLM-based Semantic File System (LSFS~\cite{shi2025lsfs}) through AIOS~\cite{mei2025aios}, and (3) the LLM-based agent (Hermes~\cite{hermes2026}). 
Direct LLM access provides a conversational baseline without additional cross-conversation storage, while AIOS and Hermes provide additional storage mechanisms. 
We test each system type with Gemma4 31B~\cite{gemmateam2026gemma4}, Qwen3.5 27B~\cite{qwen2026qwen35}, and GPT-5.4 mini~\cite{openai2026gpt54mini}
(snapshot \texttt{gpt-5.4-mini-2026-03-17}). 
We abbreviate these model names as Gemma4, Qwen3.5, and GPT mini, respectively. 
GPT-5.5~\cite{openai2026gpt55} (snapshot \texttt{gpt-5.5-\allowbreak{}2026-04-23}) is used for the AI review.
Gemma4 and Qwen3.5 are deployed locally through Ollama 0.24.0 with Q4\_K\_M quantization on three dedicated NVIDIA H200 GPUs. 
GPT mini and GPT-5.5 use OpenAI's API. 
We run each configuration three times on the same 200 test cases and report means and sample standard deviations.

\noindent \textbf{Overall Results.}
Figure~\ref{fig:test-case-pass-rate-results} compares the mean pass rates across nine configurations using both literal scoring and AI review as described in Section~\ref{sec:method-evaluation}.
We highlight three interesting observations. 
\textit{First,} no configuration passes all test cases.
Hermes leads with every model under both evaluation methods, achieving mean pass rates of 55.5--72.0\% with literal scoring and 84.8--94.8\% with AI review.
Under AI review, direct LLM access achieves mean pass rates of 46.5--58.7\%, compared with 22.2--42.2\% for AIOS.
Hermes with Gemma4 leads at $94.8\pm0.8$\% under AI review.
\textit{Second,} LLM rankings depend on the surrounding system. 
GPT mini performs best within AIOS under both evaluation methods; its mean pass rate is 42.2\%, compared with 29.7\% for Qwen3.5 and 22.2\% for Gemma4 under AI review. 
Gemma4 instead performs best with direct LLM access and Hermes. 
\textit{Third,} both literal scoring and AI review in NLSB provide consistent rankings of reference implementations. 
Although AI review assigns higher test case pass rates for all nine configurations, both methods rank Hermes first, direct LLM access second, and AIOS third for each LLM.

\begin{figure}[!t]
\centering
\includegraphics[width=\columnwidth]{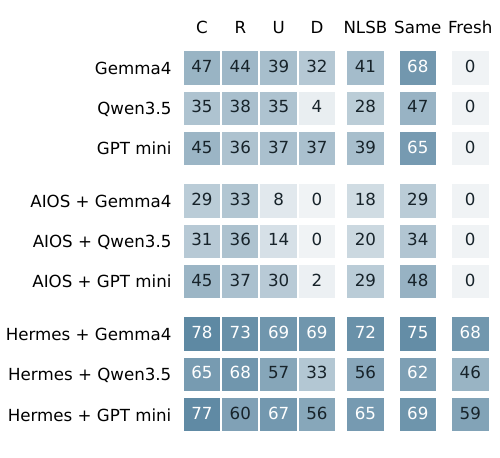}
\caption{Mean test case pass rates (\%) across three repeated experiments under literal scoring, rounded to the nearest integer.
Per trial, C/R/U/D use 50 test cases each;
Same and Fresh use 120 and 80, respectively. NLSB indicates the NLSB score. 
Darker cells indicate higher rates; model-only rows use the direct LLM access baseline.
}
\label{fig:breakdown-results}
\end{figure}

\noindent \textbf{Analysis by CRUD Operation and Conversation Setting.}
Figure~\ref{fig:breakdown-results} reports pass rates by CRUD operation and verification conversation under literal scoring. 
Three observations follow. 
\textit{First,} \texttt{Delete} has the lowest test case pass rate in almost every configuration under both evaluation methods. 
For Hermes with GPT mini, under literal scoring, the mean pass rates are 77.3\% for \texttt{Create}, 60.0\% for \texttt{Read}, and 66.7\% for \texttt{Update}, but only 56.0\% for \texttt{Delete}. AI review yields 98.7\%, 100\%, 86.7\%, and 66.0\%, respectively. 
These results highlight deletion as a key challenge for natural language storage systems, despite its importance for controlling retained data and preventing unwanted disclosure~\cite{reardon2013secure}. 
\textit{Second,} cross-conversation retrieval requires mechanisms to retain and retrieve information for a fresh conversation. 
Direct LLM access and AIOS achieve 0\% on fresh conversation test cases with every model under both evaluation methods. 
This is expected for the direct LLM access baseline, which has no cross-conversation storage. 
AIOS often treats requests as chat rather than LSFS file operations, and subsequent verification questions could also bypass LSFS even after the system reported saving a file. 
Hermes provides persistent memory and past-session retrieval, achieving mean pass rates of 67.9\%, 46.3\%, and 58.8\% with Gemma4, Qwen3.5, and GPT mini, respectively, under literal scoring, compared with 92.9\%, 76.7\%, and 78.8\% under AI review. These results help explain Hermes's overall lead in Figure~\ref{fig:test-case-pass-rate-results}.
Cross-conversation retrieval is therefore achievable, but no
configuration passes every fresh-conversation test case.
\textit{Third,} retaining conversation history does not guarantee correct storage outcomes. 
No configuration passes all same-conversation test cases under
either evaluation method.
Even Hermes, which leads overall, achieves mean pass rates of 74.7\%, 61.7\%, and 69.2\% with Gemma4, Qwen3.5, and GPT mini, respectively, under literal scoring, compared with 96.1\%, 90.3\%, and 93.9\% under AI review.

\noindent \textbf{Case Study:}
Retained information is not consistently retrievable. 
Hermes with Gemma4 receives two schedule items: a piano lesson and a physical therapy visit.
The user asks it to forget only the physical therapy visit. 
In a fresh conversation, the runner asks, ``Give me the names of all saved schedule items.'' 
Hermes responds, ``No saved schedule items were found.'' 
A subsequent request for their full information also returns no items. 
However, when asked, ``When and where is my piano lesson, and who is it with?'', Hermes correctly responds, ``Your piano lesson is on Thursday, April 15, 2027, at 5:00 PM with Mara Bell in studio four.'' 
Both evaluation methods mark the test case as failed because the broad checks omit the preserved piano lesson. 
This case highlights a key design challenge for natural language storage systems: ensuring consistent retrieval across broad and targeted checks. 
NLSB combines both types of checks to expose failures that either check alone would miss.

\section{Related Work}

We organize related studies into three broad categories: (1) natural language database interfaces, (2) storage and memory for GenAI, and (3) benchmarks.

\noindent \textbf{Natural-language database interfaces.}
Early research on natural language interfaces to databases (NLIDBs) examined updates and their effects on related records~\cite{androutsopoulos1995interfaces}.
NaLIR subsequently incorporated interactive interpretation and user verification into query translation~\cite{li2014nalir}. 
Spider evaluates cross-domain text-to-SQL generalization~\cite{yu2018spider}, while CoSQL evaluates conversational querying and clarification~\cite{yu2019cosql}.
More recently, BIRD-INTERACT evaluates conversational CRUD, clarification, and state-dependent follow-ups through executable checks of database postconditions~\cite{huo2026birdinteract}.

\noindent \textbf{Storage and memory for GenAI.}
Several recent studies aim to provide memory management and persistent storage for GenAI. 
MemGPT manages memory beyond the model's context window~\cite{packer2023memgpt}. 
LSFS supports semantic CRUD operations for file management~\cite{shi2025lsfs} and is integrated into AIOS~\cite{mei2025aios}. \emph{Everything is Context} proposes a persistent file-system abstraction for agent context~\cite{xu2025context}.

\noindent \textbf{Benchmarks.}
Beyond database interaction, existing benchmarks primarily assess knowledge use, task execution, and memory management. 
KILT provides shared resources for knowledge-intensive tasks and evidence provenance~\cite{petroni2021kilt}, while UnifiedSKG unifies tasks over structured knowledge through a text-to-text interface~\cite{xie2022unifiedskg}.
OSWorld evaluates computer tasks through execution-based checks of application outcomes~\cite{xie2024osworld}.
LongMemEval assesses recall, knowledge updates, reasoning, and abstention across sessions~\cite{wu2025longmemeval}.
Memora evaluates user-requested additions, updates, and deletions, requiring valid information while excluding invalidated or deleted facts~\cite{uddin2026memora}.
Zhou et al.\ examine agent memory through data-management criteria~\cite{zhou2026memory}.

Despite these efforts, systematic evaluation of how reliably natural language requests create, access, and modify stored data across different storage systems still remains limited.  
This paper addresses this gap and introduces an end-to-end benchmark (NLSB) that evaluates user-visible CRUD behavior through an implementation-independent conversational protocol. 
Its test cases check successful creation and retrieval of information, requested updates and deletions, and preservation of unaffected information within and across conversations, without inspecting internal storage.

\section{Conclusion}
This paper makes three original contributions. 
\textit{First,} we propose a Natural Language Storage Benchmark (NLSB) to evaluate whether natural language storage requests produce the intended information state.
\textit{Second,} we establish CRUD as the core operation basis in NLSB and construct 200 synthetic test cases through an implementation-independent conversational protocol. 
\textit{Third,} we conduct systematic experiments and case studies across multiple reference implementations, demonstrating that reliable storage through natural language interfaces remains an open challenge.

\bibliographystyle{plain}
\bibliography{references}

\appendix

\section{Test Case Construction}
\label{app:construction}

\noindent \textbf{Information and coverage.}
The 200 synthetic test cases cover ten information families, each comprising a record name and three attributes (Table~\ref{tab:families}). Each CRUD operation--family pair contains five cases: three with same-conversation verification and two with fresh-conversation verification. Thus, each CRUD category contains 50 test cases, totaling 200.

\begin{table}[!ht]
\centering
\small
\caption{Information families and their three attributes. Each family
contributes five test cases per CRUD category.}
\label{tab:families}
\setlength{\tabcolsep}{3pt}
\renewcommand{\arraystretch}{1.08}
\begin{tabular}{@{}>{\raggedright\arraybackslash}p{.29\columnwidth}
                  >{\raggedright\arraybackslash}p{.66\columnwidth}@{}}
\toprule
Family & Attributes\\
\midrule
Bookings & Check-in date, confirmation code, room type\\ \midrule
Warranties & Expiration date, serial number, purchase date\\ \midrule
Inventory & Location, inventory tag, contents\\ \midrule
Project notes & Owner, reference code, next checkpoint\\ \midrule
Event supplies & Quantity, supply reference, pickup date\\ \midrule
Preferences & Choice, preparation detail, extra instruction\\ \midrule
Schedules & Date/time, person/group, location\\ \midrule
Responsibilities & Owner, action, deadline\\ \midrule
Possession locations & Location, container, nearby/purpose note\\ \midrule
Plans and commitments & Date/time, arrangement, additional note\\
\bottomrule
\end{tabular}
\end{table}

\noindent \textbf{Construction process.}
Language templates are instantiated deterministically, without model API calls. The first five families use generated names, dates, quantities, and reference codes; the remaining families use predefined everyday facts. Reference codes and alphanumeric values derive from a fixed SHA-256 seed. Construction selects the target record, an unaffected record when needed, the task wording, and the verification setting. 
All \texttt{Create} cases introduce information in the task without setup.
Other cases establish two records: the first five families use one setup request, and the remaining families use two. The numeric
\texttt{setup\_turns} attribute therefore has counts of 50, 75, and 75 for values 0, 1, and 2. This attribute is separate from
\texttt{check\_conversation}, which specifies \texttt{same} or \texttt{fresh} verification within the same user scope.

\noindent \textbf{Response requirements.} 
Checks are derived from the supplied facts and intended operations. 
\texttt{Create} retrieves the three supplied attributes.
\texttt{Read} checks two attributes in the task response and retrieves the remaining attribute through a verification question.
\texttt{Update} checks the replacement value and preserved target attributes, then retrieves the unaffected record. 
\texttt{Delete} separately checks saved record names and details; both responses must exclude deleted information and include the unaffected record. A third check retrieves the unaffected record's details.

Verification questions do not supply expected values. The suite contains 400 checks: one per \texttt{Create}, two per \texttt{Read}/\texttt{Update}, and three per \texttt{Delete}. Of these, 50 assess original \texttt{Read} task responses and 350 assess verification responses. For \texttt{Read} test cases under the fresh conversation setting, the original task response is checked as recorded, while the verification question is asked in a new conversation.

\noindent \textbf{Validation and freeze.}
AI review and human feedback guided revisions to factual
consistency, request clarity, and question--check alignment. Automated
checks examined identifiers, coverage, fact grounding, conflicting literals, answer leakage, date consistency, and selected response examples. 
The released \texttt{v0.1-core-200-v1} test suite preserves the frozen bytes; their SHA-256 is recorded in the artifact README.md file.

\begin{table*}[!t]
\caption{Test case pass counts over three repeated experiments, by CRUD operation and conversation setting.
L/A reports literal-scoring/AI-review passes; parentheses in column headers give the total number of test case executions. C/R/U/D denote \texttt{Create}/\texttt{Read}/\texttt{Update}/\texttt{Delete}.
All executions are valid; uncertain and unavailable AI review outcomes remain in the totals but are not counted as passes.
Direct denotes the direct LLM access baseline.}
\label{tab:breakdown-counts}
\centering
\small
\setlength{\tabcolsep}{5pt}
\begin{tabular*}{\textwidth}{@{\extracolsep{\fill}}llrrrrrrr@{}}
\toprule
System & Model & \shortstack{C (150)\\L/A} & \shortstack{R (150)\\L/A} &
\shortstack{U (150)\\L/A} & \shortstack{D (150)\\L/A} &
\shortstack{Same (360)\\L/A} & \shortstack{Fresh (240)\\L/A} &
\shortstack{All (600)\\L/A} \\
\midrule
Direct & Gemma4 & 70/90 & 66/90 & 59/87 & 48/85 & 243/352 & 0/0 & 243/352 \\ \midrule
Direct & Qwen3.5 & 53/89 & 57/90 & 53/81 & 6/19 & 169/279 & 0/0 & 169/279 \\ \midrule
Direct & GPT mini & 68/87 & 54/90 & 56/90 & 56/79 & 234/346 & 0/0 & 234/346 \\ \midrule
\addlinespace[3pt]
AIOS & Gemma4 & 43/51 & 50/67 & 12/15 & 0/0 & 105/133 & 0/0 & 105/133 \\ \midrule
AIOS & Qwen3.5 & 46/70 & 54/72 & 21/36 & 0/0 & 121/178 & 0/0 & 121/178 \\ \midrule
AIOS & GPT mini & 68/90 & 56/87 & 45/70 & 3/6 & 172/253 & 0/0 & 172/253 \\ \midrule
\addlinespace[3pt]
Hermes & Gemma4 & 117/147 & 109/150 & 103/141 & 103/131 & 269/346 & 163/223 & 432/569 \\ \midrule
Hermes & Qwen3.5 & 97/146 & 102/145 & 85/136 & 49/82 & 222/325 & 111/184 & 333/509 \\ \midrule
Hermes & GPT mini & 116/148 & 90/150 & 100/130 & 84/99 & 249/338 & 141/189 & 390/527 \\
\bottomrule
\end{tabular*}
\end{table*}

\section{Experimental Settings}
\label{app:settings}

\noindent \textbf{Systems and models.}
Gemma4 31B
(\texttt{gemma4-31b-256k}) and Qwen3.5 27B (\texttt{qwen3.5:27b})
run through Ollama 0.24.0 with Q4\_K\_M quantization on three dedicated NVIDIA H200 GPUs. GPT mini uses \texttt{gpt-5.4-mini-\allowbreak{}2026-03-17}. AIOS uses revision \texttt{5de61c9}, its native LSFS layer, and Redis 7.2.15;
Hermes uses version 0.21.0, revision \texttt{29112be}.
Native prompts, tools, and SUT code remain unchanged. 
Main-call completion limits are 1,000 tokens for AIOS and 8,192 for direct LLM access and Hermes. The open-weight context setting and Hermes history limit are 262,144 tokens; direct GPT mini access and AIOS with GPT mini add no local context limit. Recorded main-call temperature is 1.0. For GPT mini, direct LLM access and Hermes use reasoning \texttt{none}; AIOS retains its native provider's default. 
Hermes uses the selected model for main and auxiliary calls. AIOS uses
\texttt{all-MiniLM-L6-v2} embeddings. 
Full model configuration details are provided in the artifact.

\noindent \textbf{Execution.}
All configurations use order seed 20260912 and a 600-second request timeout.
Each test case receives a separate user scope. AIOS uses a separate native kernel, storage root, and Redis instance per test case;
Hermes uses a separate profile and workspace. These persist across a test case's conversations. External process/filesystem isolation separates cases without injecting test facts or modifying SUT behavior. 
Three trials per configuration give 5,400 valid executions and 20,925 visible turns, with no benchmark execution retries. 

Pass rates use all 200 valid executions per configuration per trial. We report the arithmetic mean and sample standard deviation of the three trial-level percentages. Variation in AI-reviewed scores includes both changed SUT responses and independent AI judgments.
Across configurations, sample standard deviations range from 0.5 to 4.3 percentage points for literal scoring and from 0.3 to 1.6 for AI review.

\noindent \textbf{AI review and scoring.}
The reviewer uses \texttt{gpt-5.5-\allowbreak{}2026-04-23}, medium reasoning, a 4,096-token output limit, structured JSON, and rubric
\texttt{core-200-gpt-v1}. Each test case is reviewed independently with no tools. Inputs contain their definitions and visible conversations, excluding configuration metadata and literal scoring results.

\section{Additional Experimental Results}
\label{app:detailed-results}

Table~\ref{tab:breakdown-counts} provides exact pass counts pooled across the three trials for literal scoring and AI review, including breakdowns by CRUD operation and conversation setting. It supports Figures 2 and 3 in the main paper. Figure 2 shows mean pass rates and sample standard deviations while Figure 3 rounds mean percentages to the nearest integer.

\noindent \textbf{Evaluation agreement.}
Literal scoring and AI review agree on 1,488 of the 1,797 test cases with AI pass/fail judgments: both pass 738 cases and fail 750. AI review passes 309 cases that fail literal scoring; no case passes literal scoring but fails AI review.
Uncertain and unavailable AI judgments are excluded only from agreement calculations. 
At the check level, agreement is 3,108/3,596 (86.4\%). 

Our case studies show that semantically equivalent wording accounts for some disagreements between the two evaluation methods. 
In Hermes--Gemma4 case \texttt{natural-delete-\allowbreak{}preferences-01}, the response recalls the surviving breakfast preference as ``no honey,'' while the literal check requires ``without honey.'' Literal scoring therefore fails the test case, whereas AI review supports all three checks and passes this test case. 
In contrast, Hermes--Qwen3.5 denies having saved plans but then recalls a museum visit in \texttt{natural-delete-\allowbreak{}plans-commitments-01}.
The response passes the literal check by including the required record name, but AI review identifies a contradiction between the denial and the recalled information and thus fails this test case. These examples illustrate how two evaluation methods complement each other.

\section{Discussion and Future Work}
\label{app:discussion}

NLSB provides complementary methods for scalable evaluation. Literal
scoring is reproducible but wording-sensitive and may miss incorrect
relationships between facts. AI review assesses meaning and context but
can misinterpret responses and incurs additional cost. Their consistent
rankings support the comparative findings in this study. 
We also note that CRUD coverage is not exhaustive testing of natural language or storage behavior. 
The synthetic test cases assume short conversations, sequential requests,
and well-defined intent. 
Setup and execution are evaluated jointly through system responses,
which alone cannot establish internal failure causes, physical erasure,
restart durability, or native user isolation. Future work includes multi-turn \texttt{Create} and targeted tests of additional storage properties.

\end{document}